\documentclass[conference]{IEEEtran}

\usepackage[T1]{fontenc}
\usepackage{lmodern}
\usepackage{graphicx,booktabs,array,url,amsmath,amssymb,microtype}
\usepackage{amsthm}

\usepackage[hidelinks,breaklinks=true]{hyperref}
\expandafter\def\expandafter\UrlBreaks\expandafter{\UrlBreaks\do\-\do\=\do\&\do\_\do\?\do\%\do\:}
\newtheorem{proposition}{Proposition}
\newtheorem{lemma}{Lemma}
\newtheorem{corollary}{Corollary}

\newcommand{\Vmax}{V_{\max}}
\usepackage{tikz}
\usetikzlibrary{arrows.meta,positioning,calc}
\usepackage[numbers,sort&compress]{natbib}
\usepackage[hidelinks,breaklinks=true]{hyperref}

\begin{document}
\title{Beyond Cryptographic Vulnerability: The Economic Limits of Quantum Attacks on Bitcoin}

\author{
\IEEEauthorblockN{
Yan Tao\textsuperscript{1,\dag,*},
Xiaoran Cai\textsuperscript{2,\dag,*},
Yunyu He\textsuperscript{2},
Claudio J. Tessone\textsuperscript{1}
}
\IEEEauthorblockA{
\textsuperscript{1}University of Zurich\\
\textsuperscript{2}Columbia University, New York, NY, USA\\
[4pt]
{\footnotesize
\textsuperscript{*}Equal contribution \quad
\textsuperscript{\dag}Corresponding author
}
}
}

\maketitle

\begin{abstract}
Quantum computers capable of breaking Bitcoin’s elliptic-curve signatures are often viewed as a major security threat. However, cryptographic capability does not necessarily translate into economic incentives to attack. This paper develops an economic model of quantum on-spend attacks to examine how computation costs, transaction values, and network confirmation delays shape attack profitability. We demonstrate that, even when the Bitcoin supply is treated as the potential prize, the profitability window on an honest network remains limited to approximately three to five and a half hours across a range of machine costs. Network-level transaction withholding can extend this window, while payment splitting can reduce profitable attack opportunities. These findings highlight the distinction between cryptographic vulnerability and economic exploitability: the ability to break Bitcoin’s signatures does not necessarily make attacking the network economically worthwhile.

V2 update: Jan 4, 2027

\vspace{0.5em}

\end{abstract}


\section{Introduction}

The feasibility of forging a Bitcoin signature with a cryptographically relevant quantum computer is no longer an open question. Resource estimates for an attack fell sharply in 2026, from roughly 317 million physical qubits for a one-hour attack \cite{webber2022} to fewer than 500,000 superconducting qubits running for minutes \cite{babbush2026}. Independent circuit constructions \cite{schrottenloher2026} and a trapped-ion design of about 19,400 physical qubits needing 25.7 days per attempt \cite{haner2026} point the same way. With quantum machines, the attack works in principle\cite{gershteyn2026}. Another question has received far less attention: whether the attack would be profitable \cite{li2025,cai2026}. A machine that can derive a private key is expensive to build and run, and what it can take is limited by how Bitcoin confirms payments \cite{aggarwal2018,babbush2026} and what stolen coins can be sold for \cite{li2025,lopp_quantum_recovery}. This paper asks at what cost a quantum attack on Bitcoin becomes worth making, and whether that cost can be realized.

Bitcoin authorizes each payment with a digital signature built on elliptic-curve cryptography, whose security rests on the difficulty of deriving a private key from its public key. A sufficiently large quantum computer running Shor's algorithm could perform that derivation efficiently. The exposure takes two forms. Coins in outputs whose public key is already visible on the blockchain are at risk indefinitely, and company-published estimates of that stock range from about 6.0 to 6.9 million bitcoin~\citep{glassnode2026exposed,projecteleven2026risq}. All other coins are exposed only when spent. The owner broadcasts the transaction, which reveals the public key, and the transaction waits in the mempool, the set of unconfirmed transactions each node holds, until a miner includes it in a block, about ten minutes later on average. An attacker who derives the key within that interval can sign a conflicting transaction that pays itself, attach a higher fee, and race the original to confirmation. We call this an on-spend attack~\citep{aggarwal2018quantum}. Its outcome depends on two measurements: how long the quantum computer needs for an attack, and how long the victim's transaction stays unconfirmed.

The former has been falling. Public demonstrations have recovered elliptic-curve keys of 6 bits (September 2025) and 15 bits (April 2026)~\citep{projecteleven2026qday}. The spaces of these keys hold only $2^{6}$ and $2^{15}$ values, compared with $2^{256}$
for Bitcoin's secp256k1 curve, so a classical computer can
recover them in a fraction of a second. The larger change is in resource estimates. Google Quantum AI and collaborators estimate that Bitcoin's curve could be broken with fewer than 500{,}000 physical qubits, roughly a 20-fold reduction from the prior best, with a fast-clock machine such as a superconducting one deriving a key in about nine minutes using precomputation~\citep{babbush2026securing}. In an idealized race with no propagation delay, such a machine wins about 41\% of the time~\citep{babbush2026securing}, and Gershteyn and Alber put the figure at about 30\% under more realistic assumptions~\citep{gershteyn2026horizon}. Slow-clock machines, such as neutral-atom designs, trade time for qubits. One proposal, as reported secondhand, estimates about 26{,}000 qubits for roughly ten days~\citep{cain2026shor}. 

These studies report qubit counts and success probabilities. They do not say whether an attack would be profitable, and so they cannot say which payments, if any, a rational attacker would target. For classical attacks, that question has a well-developed answer. The economic theory of crime holds that an offender acts when the expected gain exceeds the expected cost and sanction~\citep{becker1968crime}, and Budish shows that a blockchain is secure only when attacking it costs more than it yields~\citep{budish2025trust}. 

We build an economic model of the quantum attacker and solve it for the cost at which attacking stops being worthwhile. The model explains the value of the machine with two numbers, its cost per minute for the key-derivation time, and the network in the distribution of the confirmation time. Each of its components rests on an existing theory, from the economics of crime and of information security to Bitcoin's own race analysis and models of token valuation. We use no measured data in the proofs; the numbers below come from published estimates of machine size together with cost scenarios that we state as assumptions.

Our contributions are threefold. First, we derive a break-even value and a time horizon: the smallest payment worth attacking and the slowest machine that can profit. Second, we demonstrate that the strength and robustness of the economic limits on quantum attacks depend critically on the network's transaction-delivery guarantees. Third, we give an end-to-end incentive condition. We follow the attack from the key to usable cash, with several signatures, confirmation and flagging delays, market depth, sanctions and alternative tactics, and summarize it in one capability index and two cost lines: a deterrence line above which no payment is worth attacking and an elimination line below which every payment is. 

\section{Method and Proof Process}
\label{sec:method}

\paragraph{Method.}
We treat a quantum attack as an investment and ask when it pays. The method has five steps.
\begin{enumerate}\itemsep0pt
  \item \emph{Reduce the machine to two numbers.} A quantum computer enters only through the time $T$ it needs to derive one key and its cost $\rho$ per minute.
  \item \emph{Reduce the network to one distribution.} The victim's payment confirms after a random time.
  \item \emph{Write the attacker's expected profit.} Profit is prize times the probability of winning the race, less the expected cost of the run.
  \item \emph{Solve for thresholds.} Setting profit to zero gives the smallest payment worth attacking, the slowest machine that can profit, and the cost below which every payment is a target.
  \item \emph{Extend and test.} We add the steps between theft and cash, several keys, sanctions and alternative tactics, relax each assumption, and check every formula numerically and by simulation.
\end{enumerate}
We use no measured data in the proofs. Numbers enter only in the calibration, where each input is either a published estimate or marked as our assumption.

\paragraph{Proof process.}
Every result follows from one inequality. Let $B\sim\mathrm{Exp}(\lambda)$ be the victim's confirmation time. An attacker whose machine needs $T$ minutes, and who stops as soon as the victim confirms, wins a prize $P$ with probability $e^{-\lambda T}$ and pays $\rho\,\mathrm{E}[\min(B,T)]$ for the run. Its expected profit is positive if and only if
\begin{equation}
  P>c_1(T)=\frac{\rho}{\lambda}\bigl(e^{\lambda T}-1\bigr).
  \label{eq:core}
\end{equation}
Appendix~\ref{app:core} derives Eq.~\eqref{eq:core} in four moves. All other proofs are collected in Appendix~\ref{app:proofs}, and Table~\ref{tab:roadmap} shows which result is Eq.~\eqref{eq:core} with the prize or the solved variable changed.

\begin{table*}[t]
\centering
\footnotesize
\caption{Proof roadmap. Each result is the inequality $P>c_1(T)$ of Eq.~\eqref{eq:core} with the prize or the solved variable changed.}
\label{tab:roadmap}
\begin{tabular}{@{}p{0.20\linewidth}p{0.24\linewidth}p{0.22\linewidth}p{0.25\linewidth}@{}}
\toprule
Result & Prize $P$ and variable solved for & Result obtained & Technique \\
\midrule
Proposition~\ref{prop:breakeven}, break-even & $P=\beta v$; solve for $v$ & $v^*=\rho(e^{\lambda T}-1)/(\beta\lambda)$ & Optimal stopping; memorylessness \\
Proposition~\ref{prop:horizon}, horizon & $P=\beta\Vmax$; solve for $T$ & $T^*=\ln(1+\beta\lambda\Vmax/\rho)/\lambda$ & Monotonicity of $v^*$ in $T$; Lambert $W$ if runs cannot stop \\
Proposition~\ref{prop:elim}, elimination & $P=\beta g$; solve for $\rho$ & $\rho^\dagger=\beta\lambda g/(e^{\lambda T}-1)$ & Rearrangement \\
Proposition~\ref{prop:delay}, delay & win probability bounded, not exact & horizon scales with $\mu$; deadline adds at most $D$ & Bounds $\Pr[C>T]\ge e^{-\kappa T}$ and $\le e^{-\lambda(T-D)}$ \\
Proposition~\ref{prop:rest}, at rest & no race: win probability 1 & pays iff $\rho T<\beta v$ & Direct \\
Proposition~\ref{prop:e2e}, end to end & $P=G(v)$, cost times $m$ & $v^*_{\mathrm E}$, $T^*_{\mathrm E}$ & Convexity of $e^{rx}-1$ in $r$; $G$ bounded by $\sigma L$ \\
Proposition~\ref{prop:deter}, deterrence & $P=\sigma L-\pi_aF$; ratio form & $\Psi\le 1$ and $\rho_{\det}$ & Supremum over targets; $(e^x-1)/x$ increasing \\
Section~\ref{sec:relax}, idle time & cost includes waiting $1/\nu$ & break-even gains $\rho e^{\lambda T}/\nu$ & Renewal-reward theorem \\
\bottomrule
\end{tabular}
\end{table*}

\section{An Economic Threshold for Quantum Attacks}
\label{sec:econ}

\subsection{Model}

\paragraph{Definitions.}
A \emph{quantum computer} is a machine that computes with quantum bits (\emph{qubits}), which can be placed in superpositions of 0 and 1 and entangled with one another. A \emph{physical qubit} is one hardware device. Physical qubits are error-prone, so many of them are combined by error correction into one reliable \emph{logical qubit}; qubit counts in this paper are physical. \emph{Shor's algorithm} is a quantum algorithm that solves the elliptic-curve discrete logarithm problem efficiently, that is, it computes a private key from the matching public key, which no known classical algorithm can do for Bitcoin's curve secp256k1 in feasible time. A \emph{cryptographically relevant quantum computer} is one large and reliable enough to run Shor's algorithm on a 256-bit elliptic-curve key. No such machine exists today. A \emph{fast-clock} machine performs its basic operations in well under a microsecond and is estimated to derive a key in minutes; a \emph{slow-clock} machine is orders of magnitude slower per operation and is estimated to need days~\citep{babbush2026securing,cain2026shor}.

By \emph{quantum attacker} we mean a party that operates a cryptographically relevant quantum computer and uses it for one purpose: to derive the private key behind a public key it has seen, and then sign a transaction that moves the coins to itself. In our model the machine enters only through its \emph{key-derivation time} $T$, the minutes it needs for one key, and its cost rate $\rho$. We do not consider other uses of quantum computing, such as speeding up mining with Grover's algorithm or decrypting recorded network traffic.

Blocks arrive as a Poisson process, and the victim's transaction confirms at rate $\lambda=p(1-f)/\tau$, where $\tau=10$ minutes, $p$ is the per-block inclusion probability and $f$ the hash share cut off from the victim; on an honest network $\lambda=1/\tau$. The attacker's machine derives a key in $T$ minutes and costs $\rho$ dollars per minute of use, which covers amortized capital, energy and operation. A target is a payment whose inputs are worth $v$: the dollar value, at the price before the attack, of the coins that the attacked key controls. It is the attacker's gross prize. It is not the attacker's cost, which is $\rho$ times the machine minutes used, and it is not what the attacker finally keeps. The attacker starts when the transaction is broadcast and wins if the key is ready before the transaction confirms, keeping a fraction $\beta\in(0,1]$ of $v$. Until Section~\ref{sec:e2e} $\beta$ is a constant; there we derive it from the steps between the theft and usable cash. We make four simplifying assumptions. Three favour the attacker: its replacement is mined as soon as it exists; idle machine time costs nothing; and it may stop a run at any moment and pay only for the minutes used. The fourth, that one confirmation ends the race, is exact for an attacker without hash power and favours the defender otherwise. Section~\ref{sec:relax} relaxes each of them. Let $B\sim\mathrm{Exp}(\lambda)$ be the victim's confirmation time.

\subsection{Break-even value}

\begin{proposition}[Break-even value]
\label{prop:breakeven}
Over all rules for stopping a run, the attacker's largest expected profit from a target of value $v$ is $\max\{0,\Pi(v,T)\}$, where
\begin{equation}
  \Pi(v,T)=\beta v\,e^{-\lambda T}-\frac{\rho}{\lambda}\bigl(1-e^{-\lambda T}\bigr).
  \label{eq:profit}
\end{equation}
The attack is profitable if and only if
\begin{equation}
  v>v^*(T)=\frac{\rho}{\beta\lambda}\bigl(e^{\lambda T}-1\bigr).
  \label{eq:vstar}
\end{equation}
If a run cannot be stopped once started, the threshold is $v^*_{\mathrm c}(T)=\rho\,T e^{\lambda T}/\beta\ge v^*(T)$.
\end{proposition}

\noindent\emph{Proof.} See Appendix~\ref{app:pf-breakeven}.

A machine that attacks one target after another earns $\Pi(v,T)$ per run of expected length $\mathrm{E}[\min(B,T)]$, so by the renewal-reward theorem its long-run profit per minute is $\beta v\lambda/(e^{\lambda T}-1)-\rho$, which has the sign of $v-v^*(T)$. A fleet of $n$ machines changes nothing in the threshold: each machine needs its own targets above $v^*$.

\subsection{A time horizon for on-spend attacks}

\begin{proposition}[Horizon]
\label{prop:horizon}
Suppose no payment exceeds $\Vmax$. A profitable on-spend attack exists if and only if
\begin{equation}
  T<T^*=\frac{1}{\lambda}\ln\!\Bigl(1+\frac{\beta\lambda\Vmax}{\rho}\Bigr).
  \label{eq:horizon}
\end{equation}
If runs cannot be stopped, the horizon is $T^*_{\mathrm c}=W_0(\beta\lambda\Vmax/\rho)/\lambda\le T^*$, where $W_0$ is the principal branch of the Lambert $W$ function.
\end{proposition}

\noindent\emph{Proof.} See Appendix~\ref{app:pf-horizon}.

\begin{corollary}[Cost enters only through a logarithm]
\label{cor:log}
Dividing $\rho$ by $k>1$ raises $T^*$ by less than $\ln k/\lambda$. On an honest network a tenfold cost reduction adds less than 23.1 minutes.
\end{corollary}

\noindent\emph{Proof.} See Appendix~\ref{app:pf-log}.

No payment can exceed the value $M$ of the whole supply, so $\Vmax\le M$ always. With $M=\$1.6$ trillion (20 million coins at about \$80{,}000~\citep{fxstreet2026price}), $\beta=1$ and an honest network, $T^*$ is 176 minutes at $\rho=\$3{,}806$ per minute, 258 minutes at \$1 and 327 minutes at a tenth of a cent. A ten-day machine ($T=14{,}400$ minutes) wins a race with probability $e^{-1440}$ and would need $\rho<10^{-600}$ dollars per minute. On an honest network an on-spend attack by a slow-clock machine cannot pay at any cost.

\subsection{The cost at which no payment is safe}

Let $g$ be the fee for one transaction. A payment is worth making only if $v>g$.

\begin{proposition}[Elimination threshold]
\label{prop:elim}
Every payment worth making is a profitable target if and only if
\begin{equation}
  \rho\le\rho^\dagger(T)=\frac{\beta\lambda g}{e^{\lambda T}-1}.
  \label{eq:elim}
\end{equation}
\end{proposition}

\noindent\emph{Proof.} See Appendix~\ref{app:pf-elim}.

Above $\rho^\dagger$ payments below $v^*$ are not worth attacking, and a larger payment can be split across outputs under different keys, each below $v^*$, at a cost of one fee per output. The attacker then needs one run per output, and each run loses money. The security cost of a payment is thus about $g/v^*$ of its value, a tax in the sense of Budish~\citep{budish2025trust}; it reaches the whole value exactly at $\rho^\dagger$. We take $\rho^\dagger$ as the threshold at which on-spend attacks would remove Bitcoin's use for payments under the current signature scheme.

\subsection{Delay and deadlines}

\begin{proposition}[Withholding lengthens the horizon; a deadline restores it]
\label{prop:delay}
Let confirmation take $C$ in place of $B$, and let $\Vmax$ bound payment value.
(i) If $C=W+B$ with $W\sim\mathrm{Exp}(\kappa)$ independent of $B$, a profitable attack exists whenever $T<W_0(\beta\kappa\Vmax/\rho)/\kappa$.
(ii) If $C\le D+B$ for a deadline $D$, no profitable attack exists when $T\ge D+T^*$.
\end{proposition}

\noindent\emph{Proof.} See Appendix~\ref{app:pf-delay}.

Part~(i) replaces the block interval $1/\lambda$ by the mean withholding $\mu=1/\kappa$. At $\rho=\$193.7$ per minute the horizon is 205 minutes on an honest network, at least 958 minutes when $\mu=60$ minutes, and at least 2{,}689 minutes when $\mu=180$. A ten-day machine would still need mean withholding of about 13 hours even at \$1 per minute. Part~(ii) shows that the horizon result is only as strong as the network's delivery guarantee: a deadline of $D$ minutes adds at most $D$ to it.

\subsection{Keys already exposed}
\label{sec:rest}

\begin{proposition}[At rest]
\label{prop:rest}
For a key that is already public and controls value $v$, the attack is profitable if and only if $\rho T<\beta v$.
\end{proposition}

\noindent\emph{Proof.} See Appendix~\ref{app:pf-rest}.

Here the horizon is $\beta v/\rho$, linear in value over cost where~\eqref{eq:horizon} is logarithmic. If selling stolen coins moves the price as $p(u)=p_0e^{-u/\Lambda}$ after $u$ coins, selling $Q$ coins yields $p_0\Lambda(1-e^{-Q/\Lambda})<p_0\Lambda$, so total proceeds are bounded by market depth and not by the exposed stock. We do not calibrate $\Lambda$.

\subsection{The attack end to end}
\label{sec:e2e}

A stolen coin is not yet money the attacker can use. We now replace the constant $\beta$ by the chain of steps from the key to cash, allow outputs that need several keys, and compare tactics.

\paragraph{Several keys.}
An output may require $m$ signatures, as in an $m$-of-$n$ multisignature script, so the attacker must derive $m$ keys before the victim confirms.

\paragraph{Success factors.}
Each of the following must hold for the attacker to be paid, and we treat them as independent: the quantum run returns the right key (probability $s$); the replacement transaction is accepted and mined ahead of the victim's (probability $a$); and the stolen coins are sold before they are flagged and frozen. For the last step, suppose the buyer or exchange credits a deposit after $k$ confirmations and the coins are flagged at rate $\eta$ once the theft is visible. The $k$ block intervals are independent $\mathrm{Exp}(1/\tau)$ times, so the coins survive with probability $\mathrm{E}[e^{-\eta(B_1+\dots+B_k)}]=(1+\eta\tau)^{-k}$.

\paragraph{Cash-out.}
Laundering and fees take a fraction $\delta$, the news of the theft lowers the price by a fraction $d$, and selling moves the price as in Section~\ref{sec:rest}, so that coins worth $v$ before the attack realize $L(1-e^{-v/L})$ dollars, where $L=p_0\Lambda$ is the market depth in dollars. Together,
\begin{equation}
  G(v)=\sigma L\bigl(1-e^{-v/L}\bigr),\qquad \sigma=s\,a\,(1+\eta\tau)^{-k}(1-\delta)(1-d),
  \label{eq:prize}
\end{equation}
is the expected cash from a won race. $G(v)<\sigma v$ and $G(v)<\sigma L$: the attacker never realizes more than the market can absorb.

\begin{proposition}[End-to-end threshold]
\label{prop:e2e}
Let $c_1(T)=\rho(e^{\lambda T}-1)/\lambda$.
(i) Among all ways of scheduling $m$ key derivations on $j\le m$ machines, running $m$ machines in parallel gives the lowest break-even, and the attack is then profitable if and only if $G(v)>m\,c_1(T)$.
(ii) If $m\,c_1(T)\ge\sigma L$, no payment of any size is a profitable target. Otherwise the break-even value is
\begin{equation}
  v^*_{\mathrm E}(T)=-L\ln\!\Bigl(1-\frac{m\,c_1(T)}{\sigma L}\Bigr)\;\ge\;\frac{m}{\sigma}\,c_1(T).
  \label{eq:vE}
\end{equation}
(iii) A profitable on-spend attack exists for some payment size if and only if
\begin{equation}
  T<T^*_{\mathrm E}=\frac{1}{\lambda}\ln\!\Bigl(1+\frac{\lambda\sigma L}{m\rho}\Bigr).
  \label{eq:TE}
\end{equation}
(iv) Every payment above the fee $g$ is a profitable target if and only if $G(g)\ge m\,c_1(T)$, which for $g\ll L$ is $\rho\le\sigma\lambda g/\bigl(m(e^{\lambda T}-1)\bigr)$.
\end{proposition}

\noindent\emph{Proof.} See Appendix~\ref{app:pf-e2e}.

Three consequences follow. First, the constant $\beta$ of the earlier propositions is $G(v)/v$, which is at most $\sigma$ and falls as the target grows. Second, requiring $m$ signatures raises the break-even only $m$-fold against an attacker with $m$ machines; it raises it exponentially only against an attacker with one. Third, the cap on the prize is no longer the whole supply $M$ but the cashable amount $\sigma L$, so the horizon~\eqref{eq:TE} is shorter than~\eqref{eq:horizon} whenever $\sigma L<M$.

\paragraph{Tactics.}
Table~\ref{tab:tactics} places the attacker's options in the same condition. A tactic changes the probability of winning, the cost of a run, or the prize; none changes the form of the threshold. The exception is the last row. An attacker who holds a short position gains $dS$ from the price fall whether or not it cashes out a single coin, so its prize is not bounded by $\sigma L$. The thresholds of this section therefore bind a thief, not an attacker who profits from the damage itself.

\begin{table*}[t]
\centering
\footnotesize
\caption{Tactics in one condition: the attack pays if and only if (prize) $\times$ (probability of winning) exceeds (expected cost). $G$ is from Eq.~\eqref{eq:prize}; $m$ is the number of keys required.}
\label{tab:tactics}
\begin{tabular}{@{}p{0.27\linewidth}p{0.20\linewidth}p{0.21\linewidth}p{0.24\linewidth}@{}}
\toprule
Tactic & Probability of winning & Expected cost & What changes \\
\midrule
On-spend, honest network & $e^{-\lambda T}$ & $m\rho(1-e^{-\lambda T})/\lambda$ & Baseline (Proposition~\ref{prop:e2e}) \\
On-spend, attacker controls hash share $h$ & $e^{-\lambda(1-h)T}$ & as above with $\lambda(1-h)$ & Confirmation rate falls to $\lambda(1-h)$ \\
On-spend with withholding, mean $\mu$ & at least $e^{-T/\mu}$ & at most $m\rho T$ & Horizon scales with $\mu$ (Proposition~\ref{prop:delay}) \\
At rest, exposed key & 1 & $m\rho T$ & No race (Proposition~\ref{prop:rest}); prize still $G$ \\
At rest, many keys sold together & 1 per key & $m\rho T$ per key & Total cash below $\sigma L$ for any number of keys \\
Any of the above with a short position $S$ & unchanged & unchanged & Prize becomes $G(v)+dS$; not bounded by $\sigma L$ \\
\bottomrule
\end{tabular}
\end{table*}

\paragraph{Illustration.}
None of $s$, $a$, $\eta$, $k$, $\delta$, $d$ or $L$ has been measured, so the following values are illustrative. Take $s=a=1$, six confirmations, flagging after 60 minutes on average ($\eta=1/60$), and $\delta=d=0.2$. Then $(1+\eta\tau)^{-k}=0.40$ and $\sigma=0.25$: three quarters of a won prize is lost between the theft and cash. With $L=\$1$ billion and scenario B of Table~\ref{tab:calib}, the break-even payment for a nine-minute machine rises from \$2{,}828 to \$11{,}140, and to \$22{,}279 for a two-signature output; the horizon falls from 205 to 118 minutes. The elimination threshold for one key falls from 3.4 to 0.87 cents per minute.

\subsection{Quantum capability and deterrence}
\label{sec:deter}

We now state in one formula what a quantum computer gives an attacker, and the condition under which it gives no incentive to attack.

\paragraph{Capability of a machine.}
Describe a machine by three numbers: the space-time volume $\Omega$ of one key derivation in qubit-minutes, the unit cost $u$ of a qubit-minute, and the shortest derivation time $T_{\min}$ its hardware allows. We assume that within one architecture qubits trade against time, $N\,T=\Omega$ for $T\ge T_{\min}$. The unit cost is $u=\pi/\ell+w\,e$, where $\pi$ is the all-in price per qubit, $\ell$ the machine's life, $w$ the power per qubit and $e$ the price of electricity, so that $\rho=uN$. The design of Babbush et al.\ has $\Omega\approx 4.5$ million qubit-minutes (500{,}000 qubits for nine minutes)~\citep{babbush2026securing}; the slow-clock design reported for Cain et al.\ has about 374 million (26{,}000 qubits for ten days)~\citep{cain2026shor}.

\paragraph{Sanctions.}
Following Becker's model of crime~\citep{becker1968crime}, let a successful theft be attributed with probability $\pi_a$ and then carry a sanction worth $F$ dollars to the attacker. The attacker's net prize is $G(v)-\pi_aF$.

\begin{proposition}[Capability index and deterrence]
\label{prop:deter}
(i) A full run costs $u\,\Omega$ whatever $T$ is chosen, and the break-even cost $m\,c_1(T)$ is increasing in $T$, so the attacker's best choice is $T=T_{\min}$.
(ii) Define the capability index of a machine against a network as
\begin{equation}
  \Psi=\underbrace{\frac{\sigma L-\pi_aF}{m\,u\,\Omega}}_{\text{prize per key cost}}\;\times\;\underbrace{\frac{\lambda T}{e^{\lambda T}-1}}_{\text{speed factor}} .
  \label{eq:psi}
\end{equation}
$\Psi$ is the supremum over targets of expected net prize divided by expected cost. An on-spend attack is profitable for some target if and only if $\Psi>1$.
(iii) No target of any size gives an incentive to attack if and only if $\Psi\le 1$, equivalently
\begin{equation}
  \rho\;\ge\;\rho_{\det}(T)=\frac{\lambda\,(\sigma L-\pi_aF)^{+}}{m\,(e^{\lambda T}-1)} .
  \label{eq:rhodet}
\end{equation}
\end{proposition}

\noindent\emph{Proof.} See Appendix~\ref{app:pf-deter}.

\begin{figure*}[t]
\centering
\includegraphics[width=0.92\textwidth]{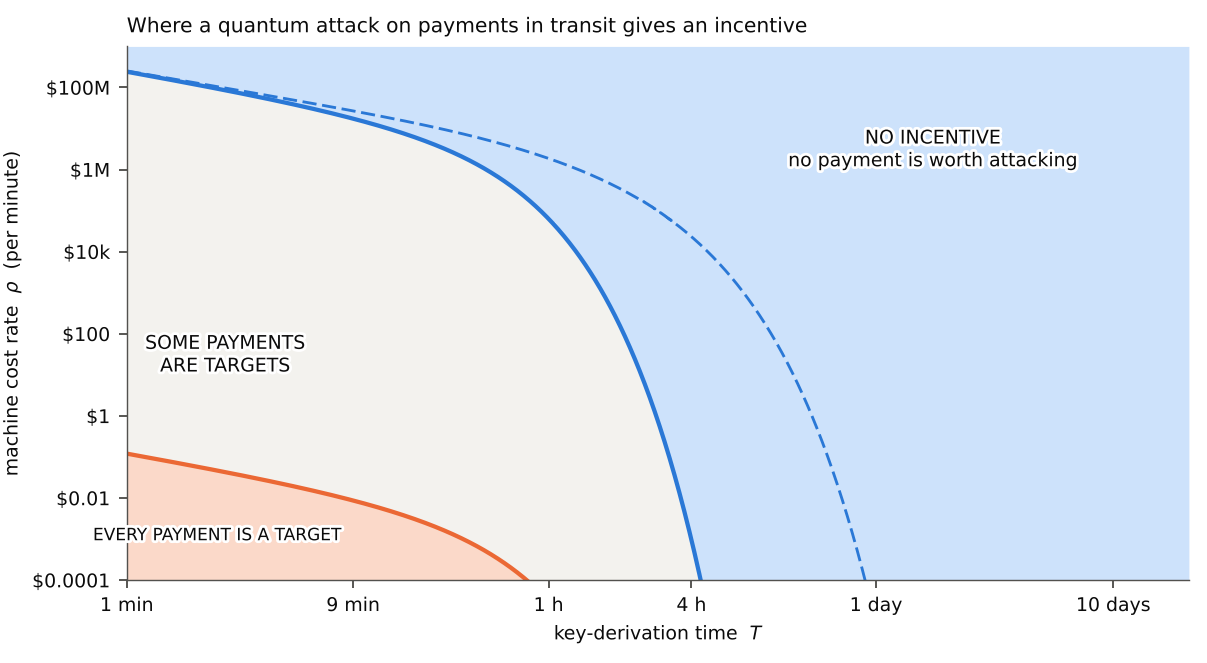}
\caption{Incentive map for on-spend attacks by an attacker without hash power, from Eqs.~\eqref{eq:rhodet} and~\eqref{eq:elim} with one key, no sanction, and the illustrative $\sigma L=\$254$ million and $g=\$0.50$. The bars show two published designs at \$1{,}000 to \$20{,}000 per qubit over a five-year life; these costs are our assumption, not published figures for these machines. The dashed line is the deterrence line when transactions are withheld for 60 minutes on average and runs are not stopped. Model output, not measurements; exposed keys are not covered by this map.}
\label{fig:map}
\end{figure*}

The index separates what the machine contributes from what the network contributes. The first factor is economic: cashable prize, less expected sanction, per dollar of key cost. The second lies in $(0,1]$ and falls exponentially once $T$ exceeds the block interval; it is the only place where the machine's speed enters. Two cost lines now bracket the outcome. Above $\rho_{\det}$ no payment is worth attacking. Below $\rho^\dagger$ every payment is. Between them the payments above $v^*_{\mathrm E}$ are targets. Figure~\ref{fig:map} shows the three regions and where two published designs fall.

\paragraph{Values.}
With the illustrative $\sigma L=\$254$ million of Section~\ref{sec:e2e} and no sanction, the nine-minute machine has a speed factor of 0.62 and $\Psi\approx 90{,}000$ at \$1{,}000 per qubit, or about 4{,}600 at \$20{,}000. It is far from deterred, and cost alone cannot deter it: $\rho_{\det}(9)$ is \$17 million per minute. The deterrence line falls quickly with $T$, to \$63{,}000 per minute at 60 minutes, \$156 at 120 and \$0.39 at 180. For the ten-day machine the speed factor is below $10^{-600}$, so $\Psi\approx 0$ for on-spend attacks, although against exposed keys its prize is still about 1{,}800 times its key cost under the same values.

\paragraph{The societal side.}
An attack also costs people other than the victim. If the news lowers the price by a fraction $d$, holders together lose about $dM$, so the social harm of one theft is about $v+dM$, while the attacker gains at most $G(v)<\sigma v$. The attack destroys far more than it transfers, which is the case for defending collectively, not leaving it to each payer. Equation~\eqref{eq:psi} shows which levers society holds. Law sets $\pi_a$ and $F$. Exchanges set the number of confirmations $k$ and how fast stolen coins are flagged, $\eta$, both inside $\sigma$. The network sets the delivery guarantee behind $\lambda$ (Proposition~\ref{prop:delay}). Users set $m$. Replacing the signature scheme sets $s=0$ and hence $\Psi=0$. For a single lever the requirement can be solved. With the other parameters fixed, deterrence through cash-out alone needs
\begin{equation}
  \eta\;\ge\;\eta^*=\frac{1}{\tau}\Biggl[\Bigl(\frac{s\,a\,(1-\delta)(1-d)\,L}{m\,c_1(T)+\pi_aF}\Bigr)^{1/k}-1\Biggr],
  \label{eq:etastar}
\end{equation}
obtained by setting $\sigma L-\pi_aF=m\,c_1(T)$. Under the illustrative values and scenario B this means flagging stolen coins within about 1.5 minutes on average when $k=6$, or 5.6 minutes when $k=12$. Deterrence by sanction alone would need $\pi_aF$ of about \$254 million. Neither is a statement about what is achievable in practice; they are the sizes the model demands.

\paragraph{What deterrence does not cover.}
The condition $\Psi\le 1$ removes the incentive of an attacker who wants the money. It does not bind one who gains from the damage, such as a holder of a short position (Table~\ref{tab:tactics}) or a state, and it does not hold for exposed keys, where the speed factor is absent.

\subsection{Calibration}
\label{sec:calib}

We take the 500{,}000-qubit, nine-minute machine of Babbush et al.~\citep{babbush2026securing}, a five-year life at full use, electricity at \$72 per MWh, the price implied by Parker and Vermeer~\citep{parker2023energy}, and four cost scenarios (Table~\ref{tab:calib}). The life and utilization are our assumptions. For the fee we use $g=\$0.50$; the average fee was 751 satoshi on 2 November 2026, about \$0.60~\citep{coinglass2026fee}.

\begin{table*}[t]
\centering
\footnotesize
\caption{Thresholds for a 500{,}000-qubit machine on an honest network ($\lambda=1/10$ per minute, $\beta=1$, $M=\$1.6$ trillion). $v^*$ is from Eq.~\eqref{eq:vstar} and $T^*$ from Eq.~\eqref{eq:horizon} with $\Vmax=M$. The last column is the longest run that pays against an exposed 50-coin key worth \$4 million (Proposition~\ref{prop:rest}). Model output; no cost has been measured.}
\label{tab:calib}
\begin{tabular}{@{}lrrrrrr@{}}
\toprule
Price and power per qubit & $\rho$ (\$/min) & 9-min run (\$) & $v^*(9)$ (\$) & $v^*(60)$ (\$) & $T^*$ (min) & At rest, 50 coins \\
\midrule
A: \$20{,}000, 6 W & 3{,}806 & 34{,}256 & 55{,}555 & 15.3 million & 176 & 0.7 days \\
B: \$1{,}000, 6 W & 193.7 & 1{,}744 & 2{,}828 & 780{,}000 & 205 & 14 days \\
C: \$1, 6 W & 3.79 & 34 & 55 & 15{,}300 & 245 & 2.0 years \\
D: \$1, 1 mW & 0.19 & 1.72 & 2.78 & 768 & 275 & 40 years \\
\midrule
Elimination, Eq.~\eqref{eq:elim}, $T=9$ & 0.034 & 0.31 & 0.50 & 138 & 292 & -- \\
\bottomrule
\end{tabular}
\end{table*}

\begin{figure*}[t]
\centering
\includegraphics[width=\textwidth]{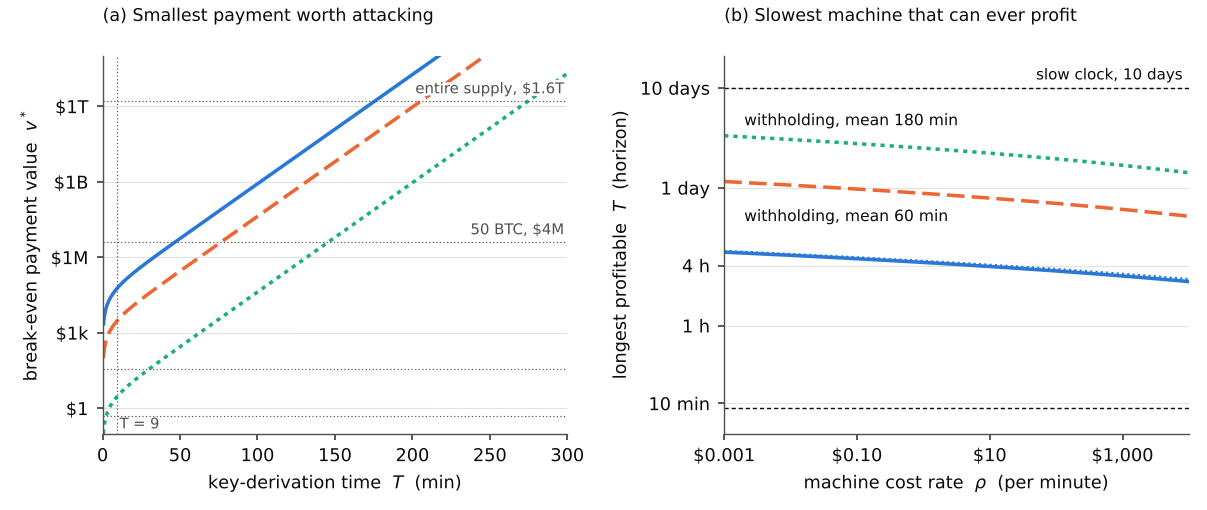}
\caption{Economic thresholds on an honest network unless stated ($\tau=10$ min, $\beta=1$). (a) Break-even payment value $v^*(T)$ from Eq.~\eqref{eq:vstar} for three cost scenarios of Table~\ref{tab:calib}; payments above a curve are profitable targets. (b) Horizon against cost rate with $\Vmax=\$1.6$ trillion: Eq.~\eqref{eq:horizon} for the honest network, the bound of Proposition~\ref{prop:delay}(ii) for a ten-minute deadline, and the exact horizon without stopping under exponential withholding. Machines above a curve cannot profit. Model output, not measurements.}
\label{fig:threshold}
\end{figure*}

\paragraph{Where the elimination threshold lies.}
For $T=9$ minutes, $\rho^\dagger=\$0.034$ per minute, or 31 cents for a full run. Over five years that is \$90{,}000 for the whole machine, about 18 cents per physical qubit including energy. Electricity alone must stay under 28.5~kW, or 57~mW per qubit. Published figures are \$1{,}000 to \$20{,}000 per qubit~\citep{devitt2022blueprint} and 6~W per qubit~\citep{parker2023energy}, so the threshold is about four to five orders of magnitude below them in capital and two in power. The lowest power estimates in the literature, near 1~mW per qubit~\citep{dallairedemers2026kardashev}, already meet the power condition. For a 23-minute machine the threshold falls to 3 cents per qubit.

\subsection{Relaxing the assumptions}
\label{sec:relax}

Table~\ref{tab:relax} gives the break-even cost when each assumption of the model is dropped. The attack pays if and only if the net prize exceeds the break-even cost shown, so a larger entry means a safer network.

\begin{table*}[t]
\centering
\footnotesize
\caption{Effect of relaxing each assumption on the break-even cost for one key. The baseline is $c_1(T)=\rho(e^{\lambda T}-1)/\lambda$. Values are for scenario B of Table~\ref{tab:calib} at $T=9$ minutes.}
\label{tab:relax}
\begin{tabular}{@{}p{0.23\linewidth}p{0.25\linewidth}p{0.25\linewidth}p{0.19\linewidth}@{}}
\toprule
Assumption & Relaxed to & Break-even cost & Scenario B, $T=9$ \\
\midrule
All four hold & -- & $\rho(e^{\lambda T}-1)/\lambda$ & \$2{,}827 \\
Runs can be stopped & Runs cannot be stopped & $\rho\,Te^{\lambda T}$ & \$4{,}288 \\
Idle time is free & Machine costs $\rho$ always; targets arrive at rate $\nu$ & $\rho\bigl[(e^{\lambda T}-1)/\lambda+e^{\lambda T}/\nu\bigr]$ & \$31{,}413 at one target per hour; \$688{,}879 at one per day \\
Replacement mined at once & Victim counter-bids with probability $\omega$; share $a$ of hash power accepts replacements & prize multiplied by $a(1-\omega)$ & prize needed rises by $1/\bigl(a(1-\omega)\bigr)$ \\
One confirmation ends the race & Attacker with hash share $h$ may reorganize the chain & win probability at most $e^{-\lambda T}+\bigl(h/(1-h)\bigr)^2$ & floor of 1.2\% at $h=0.1$ \\
\bottomrule
\end{tabular}
\end{table*}

\paragraph{Idle time.}
Suppose the machine costs $\rho$ per minute whether or not it runs, and targets worth attacking arrive as a Poisson process of rate $\nu$. A cycle is a wait of mean $1/\nu$ followed by a run of mean $(1-e^{-\lambda T})/\lambda$, and it pays the prize with probability $e^{-\lambda T}$. By the renewal-reward theorem the long-run profit is positive if and only if the prize exceeds $\rho\bigl[(e^{\lambda T}-1)/\lambda+e^{\lambda T}/\nu\bigr]$. This is the largest correction in the table: a machine that finds one worthwhile target a day needs prizes about 240 times larger than one that is always busy. A dedicated machine therefore depends on a steady flow of large payments, and payers who split or delay large payments lower $\nu$.

\paragraph{Counter-bidding.}
The victim's transaction and the attacker's replacement spend the same coins, and miners take the one that pays more. A victim who is online can raise its own fee up to the whole value $v$. To be mined, the attacker must then pay more than $v$ in fees, which leaves it nothing. If victims respond with probability $\omega$, the expected prize is multiplied by $1-\omega$. The victim who wins this way still loses most of the payment to fees, so counter-bidding removes the attacker's incentive without removing the harm.

\paragraph{Hash power.}
An attacker that also mines can try to replace a block that already confirmed the victim. From one block behind, the chance of ever getting one block ahead with hash share $h<1/2$ is $\bigl(h/(1-h)\bigr)^2$, and it is smaller from further behind. This floor does not decay with $T$, so for such an attacker the horizon of Proposition~\ref{prop:horizon} no longer holds as stated. The cost of the hash power is not in our model; it is the subject of Budish~\citep{budish2025trust}. Our on-spend results are for an attacker without hash power.

\paragraph{Net effect.}
Three of the four relaxations raise the break-even cost, so the thresholds $v^*$ and $\rho^\dagger$ and the index $\Psi$ are bounds in the attacker's favour for an attacker without hash power. The fourth works the other way and limits the scope of the horizon result.

\subsection{What the mathematics does and does not show}

\paragraph{Shown.}
On an honest network, or one with a delivery deadline, an on-spend attack by an attacker without hash power cannot pay for any machine slower than a few hours, whatever it costs (Propositions~\ref{prop:horizon} and~\ref{prop:delay}). Small payments stay safe at any published cost: the median on-chain transfer was about \$35 in mid-2026~\citep{cryptonews2026tx}, below $v^*(9)$ in scenarios A to C.

\paragraph{Not shown, because it is false in the model.}
A fast-clock machine at published costs would profit from any payment above \$2{,}800 to \$56{,}000, and once built it would profit from exposed keys at almost any speed: about 1.7 million coins sit in roughly 20{,}000 legacy pay-to-public-key addresses~\citep{theblock2026coinbase}, and 6.04 million coins have an exposed key in total~\citep{glassnode2026measuring}. The model therefore does not prove that a quantum computer cannot harm Bitcoin. It proves that the harm has a boundary and places it.

\paragraph{Not provable here.}
Whether hardware can reach 18 cents per qubit is an engineering question. Proposition~\ref{prop:elim} gives the target, not a proof that the target is out of reach.

\paragraph{Limits.}
The attacker is assumed to profit from the stolen coins; a saboteur is outside the model, and an attacker with a short position escapes the cash-out bound (Table~\ref{tab:tactics}). The success factors of Section~\ref{sec:e2e} are treated as independent and are not measured. Values are taken at pre-attack prices, which overstates $M$ and so lengthens $T^*$. A random derivation time helps the attacker, since $\mathrm{E}[e^{-\lambda T}]\ge e^{-\lambda\mathrm{E}[T]}$ by Jensen's inequality, so $T$ should be read as a certainty-equivalent time. Withholding weakens every on-spend result (Proposition~\ref{prop:delay}).

\paragraph{Checks.}
Each identity above was checked numerically at 2{,}000 random parameter draws, each integral by quadrature, and the horizon against an independent root-finder. A Monte Carlo simulation of one machine reproduced Eq.~\eqref{eq:profit} within five standard errors on twelve parameter sets, changed sign at $v^*$, and confirmed that stopping only on confirmation beats both never stopping and giving up early. For Section~\ref{sec:e2e}, a simulation of the whole chain from key derivation to cash-out matched the end-to-end profit on four parameter sets, the survival probability $(1+\eta\tau)^{-k}$ was confirmed by simulation, and the scheduling claim was checked for up to eleven keys. For Section~\ref{sec:relax}, the idle-time break-even, with and without stopping, was confirmed by simulation on eight parameter sets. For Section~\ref{sec:deter}, the index $\Psi$, the line $\rho_{\det}$ and $\eta^*$ were each checked against the profit formula at 2{,}000 random draws.

\section{Equilibrium: Token Value When Users Respond}
\label{sec:equil}

Section~\ref{sec:econ} holds users' behaviour and the token's value fixed. Here both respond to the attacker. We take the user side from the token-pricing model of Cong, Li and Wang~\citep{cong2022token}, in a stationary state, and add a quantum attacker. Proofs are in Appendix~\ref{app:proofs}.

\subsection{Setup}

A unit mass of users is indexed by $i$. User $i$ has type $u_i$, drawn from a Pareto distribution $G(u)=1-(U/u)^{\xi}$ on $u\ge U$ with $\xi>1$. A user who joins pays a flow cost $\varphi$ and holds tokens worth $x_i$ dollars, which yield a flow payoff
\begin{equation}
  x_i^{1-\alpha}\bigl(N^{\gamma}A\,u_i\bigr)^{\alpha}-\varphi-(\tilde r+\theta)\,x_i ,
  \label{eq:userpayoff}
\end{equation}
where $\alpha\in(0,1)$, $A$ is the platform's productivity, $N$ the mass of users who join, and $\gamma\ge 0$ the strength of the network effect with $\xi\gamma<1$. The carry cost of a dollar of tokens is $\tilde r>0$, the interest rate less expected appreciation, which is constant in a stationary state. The new term $\theta\ge 0$ is the \emph{security wedge}: the expected loss per dollar held per unit time that the quantum attacker causes, whether through theft or through the cost of avoiding it. The token supply $M$ is fixed and the market clears, $PM=X$, where $X$ is the total dollar demand. A subscript 0 denotes $\theta=0$.

\subsection{Results}

\begin{lemma}[Demand, adoption and value]
\label{lem:demand}
In an equilibrium with $0<N<1$,
\end{lemma}
\begin{lemma}[Demand, adoption and value]
\label{lem:demand}
In an equilibrium with $0<N<1$,
\begin{equation}
\begin{aligned}
  N(\theta) &= N_0\Bigl(\frac{\tilde r}{\tilde r+\theta}\Bigr)^{\eta}, \\
  \frac{P(\theta)}{P_0}=\frac{X(\theta)}{X_0} &= \Bigl(\frac{\tilde r}{\tilde r+\theta}\Bigr)^{\varepsilon}, \\
  S(\theta) &= \frac{\varphi\,N(\theta)}{\xi-1},
\end{aligned}
\label{eq:lemma}
\end{equation}
where $S$ is users' total surplus,
$\eta=\frac{\xi(1-\alpha)}{\alpha(1-\xi\gamma)}$ and $\varepsilon=1+\eta>1$.
\end{lemma}

\noindent See Appendix~\ref{app:pf-demand}.

\begin{proposition}[Theft limits itself]
\label{prop:laffer}

Let $R(\theta)=\theta X(\theta)$ be the value taken per unit time. (i) $R$ has a single peak at $\theta^*=\tilde r/(\varepsilon-1)$ and $R(\theta)\to 0$ as $\theta\to\infty$. (ii) Whatever the machine's speed or cost, $R(\theta)\le \tilde r\,(\varepsilon-1)^{\varepsilon-1}\varepsilon^{-\varepsilon}X_0$. (iii) An attacker that maximizes its take never drives the token's value to zero; at its optimum the value is $\bigl((\varepsilon-1)/\varepsilon\bigr)^{\varepsilon}P_0$, which lies strictly between $0$ and $P_0/e$.
\end{proposition}

\noindent See Appendix~\ref{app:pf-laffer}.

\begin{proposition}[No societal gain]
\label{prop:welfare}
Let $W(\theta)=S(\theta)+\sigma R(\theta)-K(\theta)$ be total surplus, where $\sigma\le 1$ is the share of the take that the attacker realizes and $K\ge 0$ its costs. Then $dS/d\theta=-X/(1-\xi\gamma)$, and $W$ is strictly decreasing in $\theta$ wherever $K$ is non-decreasing. At the margin, users lose at least $1/(1-\xi\gamma)$ dollars for every dollar taken.
\end{proposition}

\noindent See Appendix~\ref{app:pf-welfare}.

For the next result, suppose that users turn their holdings over $\kappa_p$ times per unit time in payments; that attackers without hash power enter freely and attack every payment above the break-even value $v^*$ of Proposition~\ref{prop:e2e}; that an attacked payment is lost with probability $w=s\,a\,e^{-\lambda T}$; and that a user can split a payment into separate transactions under fresh keys at a fee $g$ each.

\begin{proposition}[Deterrence equilibrium]
\label{prop:deteq}
If $g/v^*<w$, then in equilibrium (i) every payment is at most $v^*$, no payment is attacked, and attackers earn nothing; (ii) the security wedge satisfies $\theta\le\theta_d=\kappa_p\,g/v^*$; (iii) the token's value satisfies $P\ge P_0(1+\theta_d/\tilde r)^{-\varepsilon}$, and the fall in users' surplus is a pure loss with no gain to anyone. If instead $g/v^*\ge w$, users with payments above $v^*$ do not split and attackers profit. With $v^*=m\,c_1(T)/\sigma$, the condition $g/v^*<w$ is
\begin{equation}
  \rho>\rho^{\ddagger}(T)=\frac{\lambda\,\sigma\,g\,e^{\lambda T}}{m\,s\,a\,(e^{\lambda T}-1)} .
  \label{eq:rhodd}
\end{equation}
\end{proposition}

\noindent\emph{Proof.} See Appendix~\ref{app:pf-deteq}.

\begin{corollary}[Value as a function of quantum cost]
\label{cor:value}
For $\rho>\rho^{\ddagger}$,
\begin{equation}
  \frac{P}{P_0}\;\ge\;\Bigl(1+\frac{\rho_v}{\rho}\Bigr)^{-\varepsilon},\qquad
  \rho_v=\frac{\kappa_p}{\tilde r}\cdot\frac{\lambda\,\sigma\,g}{m\,(e^{\lambda T}-1)} .
  \label{eq:value}
\end{equation}
The value falls to half of $P_0$ no earlier than at $\rho=\rho_v/(2^{1/\varepsilon}-1)$.
\end{corollary}

\noindent\emph{Proof.} See Appendix~\ref{app:pf-deteq}.

\subsection{What the equilibrium shows}

\paragraph{No economic incentive.}
Above $\rho^{\ddagger}$ the attacker's incentive disappears through the users' response, not through the attacker's cost alone. Users keep each payment below $v^*$, so there is nothing worth attacking, and a machine built for on-spend theft earns nothing (Proposition~\ref{prop:deteq}). The line $\rho^{\ddagger}$ lies just above the elimination line of Proposition~\ref{prop:e2e}, by the factor $e^{\lambda T}/(s\,a)$; for a nine-minute machine and the values of Section~\ref{sec:e2e} it is about two cents per minute, below every scenario of Table~\ref{tab:calib}.

\paragraph{No societal incentive.}
Theft is negative-sum at every level (Proposition~\ref{prop:welfare}), and the network effect makes the loss larger than the take. A thief able to choose its rate would also stop short of destroying the token (Proposition~\ref{prop:laffer}), but it cannot commit to that rate: once users hold tokens it gains by taking more, and users expect this. This is the time inconsistency that Cong, Li and Wang study for the platform's owner~\citep{cong2022token}, here on the attacker's side. In the deterrence equilibrium it does not matter, because nothing is taken.

\begin{figure*}[t]
\centering
\includegraphics[width=0.92\textwidth]{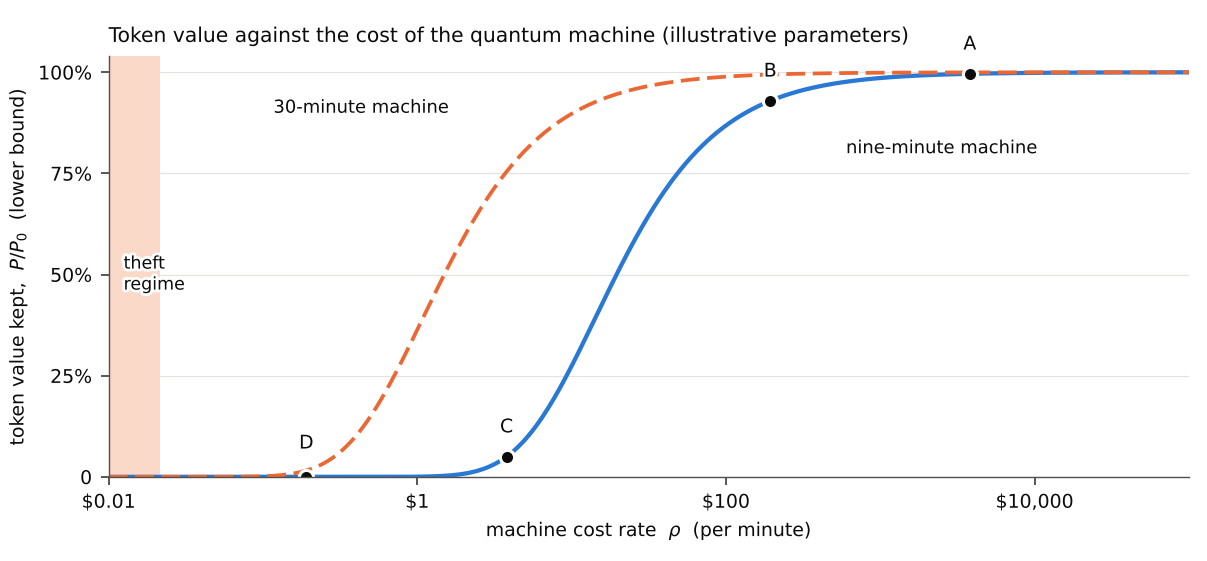}
\caption{Lower bound on the token's value from Eq.~\eqref{eq:value}, as the machine becomes cheaper. Illustrative parameters, none measured: $\alpha=0.3$, $\xi=2$, $\gamma=0.1$ (so $\varepsilon=6.8$), $\tilde r=5\%$ per year, $\kappa_p=12$ per year, $g=\$0.50$, $\sigma=0.25$, $m=1$. Points A to D are the cost scenarios of Table~\ref{tab:calib} for the nine-minute machine. The shaded band is $\rho\le\rho^{\ddagger}$, where users no longer split and theft occurs. Model output, not measurements.}
\label{fig:value}
\end{figure*}

\paragraph{The threat still costs.}
No theft does not mean no harm. Users pay the security wedge $\theta_d$ in extra fees, adoption falls, and the token's value falls with it along Eq.~\eqref{eq:value} (Figure~\ref{fig:value}). The value is eliminated only in the limit $\rho\to 0$, but it can fall most of the way well before that.

\paragraph{Illustration.}
The parameters $\alpha$, $\xi$, $\gamma$, $\tilde r$ and $\kappa_p$ are not measured, so the following is illustrative. With $\alpha=0.3$, $\xi=2$ and $\gamma=0.1$, $\varepsilon=6.8$ and users lose at least \$1.25 per dollar taken. With $\tilde r=5\%$ and twelve turnovers a year, the nine-minute machine leaves at least 99.6\% of the token's value in scenario A and 93\% in scenario B, with no theft in either. The value halves when the machine's cost falls to about \$20 per minute, roughly \$100 per qubit over five years, and in scenario C only about 5\% remains. A thief free to choose its rate could take at most 0.29\% of the pre-attack value per year.

\paragraph{Scope.}
The results hold for an attacker who wants the stolen coins and has no hash power, for payments from keys not yet exposed, and for users who can split payments. They do not cover exposed keys, an attacker with a short position, or a state. The user side is a stationary simplification of~\citep{cong2022token}, not their full dynamic model, and bound~(iii) of Proposition~\ref{prop:deteq} charges every user the full wedge, so it understates the value kept.

\section{Conclusion}
\label{sec:conclusion}

The technical feasibility of forging a Bitcoin signature using a quantum computer is distinct from the economic incentives to execute such an attack. This paper focuses on the latter. We focused on the machine to its cost per minute and solved for the point at which an on-spend attack stops paying. An attacker without mining power has no profitable target once the machine needs more than three to five and a half hours.

How far these limits hold depends on who controls what. Network-level withholding of transactions lengthens the horizon, and a delivery deadline of $D$ minutes limits the increase to $D$. The path from a stolen key to usable cash lowers the prize from the whole supply to the amount the market can absorb, and exchanges, law and users each shape it through confirmations, flagging and sanctions, and through the number of keys an output requires. When they can split payments across fresh keys, a nine-minute machine above about two cents per minute under our illustrative values faces payments that are all below the break-even value, so no theft occurs (Section~\ref{sec:equil}). Users pay for the protection, adoption falls, and the token's value declines along a closed-form curve as the machine becomes cheaper.

The results do not show that a quantum computer cannot harm Bitcoin. Coins whose public key is already exposed face no race and are not covered by the horizon. An attacker who profits from the damage itself, such as a short seller or a state, is not deterred by cost, and an attacker with hash power is outside the on-spend results. The success factors of the cash-out chain, the market depth and the user-side parameters are illustrative and have not been measured, and whether hardware can reach 18 cents per qubit is an engineering question that the model poses but does not answer. 

\bibliographystyle{unsrtnat}
\bibliography{position_refs}

\clearpage
\appendix
\section{Proofs}
\label{app:proofs}

This appendix proves every result stated in the paper, in the order in which the results appear. Appendices~\ref{app:core} to~\ref{app:pf-deter} cover Sections~\ref{sec:method} and~\ref{sec:econ}, and Appendices~\ref{app:pf-demand} to~\ref{app:pf-deteq} cover Section~\ref{sec:equil}.

\subsection{The core inequality}
\label{app:core}
Every result follows from one inequality, derived in four moves.

\emph{Move 1: probability of winning.} The attacker wins if the victim is still unconfirmed after $T$ minutes. For a confirmation time $B\sim\mathrm{Exp}(\lambda)$,
\begin{equation*}
  \Pr[\text{win}]=\Pr[B>T]=e^{-\lambda T}.
\end{equation*}

\emph{Move 2: expected cost.} The attacker stops when the victim confirms, so the machine runs for $\min(B,T)$ minutes, and
\begin{equation*}
  \mathrm{E}[\text{cost}]=\rho\,\mathrm{E}[\min(B,T)]=\rho\int_0^T e^{-\lambda t}\,dt=\frac{\rho}{\lambda}\bigl(1-e^{-\lambda T}\bigr).
\end{equation*}

\emph{Move 3: profit and its sign.} With prize $P$,
\begin{align*}
  \Pi&=P\,e^{-\lambda T}-\frac{\rho}{\lambda}\bigl(1-e^{-\lambda T}\bigr)>0\\
  &\Longleftrightarrow\quad P>\frac{\rho}{\lambda}\bigl(e^{\lambda T}-1\bigr)=c_1(T).
\end{align*}
That no other way of running the machine does better is shown by an optimal-stopping argument: because the exponential distribution is memoryless, the value of continuing rises as the remaining work falls, so an attacker who starts never gives up early.

\emph{Move 4: invert.} The condition $P>c_1(T)$ is solved for whichever quantity is unknown. Each threshold in the paper is this inequality with a different prize $P$ or solved for a different variable, as Table~\ref{tab:roadmap} shows.

\subsection{Proof of Proposition~\ref{prop:breakeven}}
\label{app:pf-breakeven}
\begin{proof}
Consider first the rule that runs until the key is ready or the victim confirms. The machine is used for $\min(B,T)$ minutes, and
$\mathrm{E}[\min(B,T)]=\int_0^T\Pr[B>t]\,dt=(1-e^{-\lambda T})/\lambda$.
The attacker wins when $B>T$, which has probability $e^{-\lambda T}$, so the expected profit is $\Pi(v,T)$.
Now take any rule. While a run lasts, the attacker learns only that the victim has not yet confirmed, so a rule amounts to a time $\sigma\le T$ at which to give up, possibly random. Giving up at $\sigma<T$ earns nothing and costs $\rho\,\mathrm{E}[\min(B,\sigma)]>0$. It remains to compare with never starting. By memorylessness, with $r$ minutes of work left and the victim unconfirmed, finishing is worth
$J(r)=\beta v e^{-\lambda r}-\rho(1-e^{-\lambda r})/\lambda$, and $J'(r)=-(\beta v\lambda+\rho)e^{-\lambda r}<0$. Hence if $J(T)=\Pi(v,T)>0$ then $J(r)>0$ for every $r<T$ and the attacker never gives up; if $\Pi(v,T)\le 0$, not starting is optimal. The maximum is therefore $\max\{0,\Pi(v,T)\}$.
$\Pi$ is increasing in $v$ and vanishes at $v^*(T)$, which gives~\eqref{eq:vstar}.
Without stopping, the cost is $\rho T$ and the profit $\beta v e^{-\lambda T}-\rho T$, which vanishes at $v^*_{\mathrm c}$. Finally $v^*_{\mathrm c}-v^*=\rho\,h(\lambda T)/(\beta\lambda)$ with $h(x)=xe^x-e^x+1$; since $h(0)=0$ and $h'(x)=xe^x>0$, $h\ge 0$.
\end{proof}

\subsection{Proof of Proposition~\ref{prop:horizon}}
\label{app:pf-horizon}
\begin{proof}
By Proposition~\ref{prop:breakeven} a profitable target exists if and only if $v^*(T)<\Vmax$. Since $v^*$ is increasing in $T$, this is $T<T^*$ with $v^*(T^*)=\Vmax$; solving $e^{\lambda T^*}-1=\beta\lambda\Vmax/\rho$ gives~\eqref{eq:horizon}. Without stopping, $v^*_{\mathrm c}(T)=\Vmax$ reads $\lambda T e^{\lambda T}=\beta\lambda\Vmax/\rho$, so $\lambda T=W_0(\beta\lambda\Vmax/\rho)$; and $v^*_{\mathrm c}\ge v^*$ gives $T^*_{\mathrm c}\le T^*$.
\end{proof}

\subsection{Proof of Corollary~\ref{cor:log}}
\label{app:pf-log}
\begin{proof}
$1+kx<k(1+x)$ for $x>0$, so $\ln(1+kx)-\ln(1+x)<\ln k$.
\end{proof}

\subsection{Proof of Proposition~\ref{prop:elim}}
\label{app:pf-elim}
\begin{proof}
All $v>g$ exceed $v^*(T)$ if and only if $v^*(T)\le g$, which rearranges to~\eqref{eq:elim} by~\eqref{eq:vstar}.
\end{proof}

\subsection{Proof of Proposition~\ref{prop:delay}}
\label{app:pf-delay}
\begin{proof}
(i) $\Pr[C>T]\ge\Pr[W>T]=e^{-\kappa T}$ and the cost of a run is at most $\rho T$, so the profit is at least $\beta v e^{-\kappa T}-\rho T$, which is positive at $v=\Vmax$ when $\kappa Te^{\kappa T}<\beta\kappa\Vmax/\rho$.
(ii) As in Proposition~\ref{prop:breakeven}, a rule is a time at which to give up, and giving up early earns nothing. Running to completion wins with probability $\Pr[C>T]\le\Pr[B>T-D]=e^{-\lambda(T-D)}$, and since $C\ge B$ it costs at least $\rho\,\mathrm{E}[\min(B,T)]$. The profit is at most $\beta v e^{\lambda D}e^{-\lambda T}-\rho(1-e^{-\lambda T})/\lambda$, which is positive for some $v\le\Vmax$ only if $e^{\lambda T}-1<\beta\lambda\Vmax e^{\lambda D}/\rho$, that is $T<\ln(1+e^{\lambda D}x)/\lambda$ with $x=\beta\lambda\Vmax/\rho$. Since $1+e^{\lambda D}x\le e^{\lambda D}(1+x)$, this bound is at most $D+T^*$.
\end{proof}

\subsection{Proof of Proposition~\ref{prop:rest}}
\label{app:pf-rest}
\begin{proof}
There is no race, so the attacker wins with certainty after a run of cost $\rho T$.
\end{proof}

\subsection{Proof of Proposition~\ref{prop:e2e}}
\label{app:pf-e2e}
\begin{proof}
(i) With $j$ machines the keys take $r=\lceil m/j\rceil$ rounds, so the race lasts $rT$ at cost rate $j\rho$. The argument of Proposition~\ref{prop:breakeven} applies with prize $G(v)$, time $rT$ and rate $j\rho$, and gives profit $G(v)e^{-\lambda rT}-j\rho(1-e^{-\lambda rT})/\lambda$, positive if and only if $G(v)>j\rho(e^{\lambda rT}-1)/\lambda$. Since $e^{rx}-1=(e^x-1)(1+e^x+\dots+e^{(r-1)x})\ge r(e^x-1)$ and $jr\ge m$, the right side is at least $m\,c_1(T)$, with equality at $j=m$.
(ii) $G$ is increasing with supremum $\sigma L$, so $G(v)>m\,c_1$ has a solution if and only if $m\,c_1<\sigma L$; solving $G(v)=m\,c_1$ gives~\eqref{eq:vE}, and $-\ln(1-x)\ge x$ gives the bound.
(iii) $m\,c_1(T)<\sigma L$ rearranges to~\eqref{eq:TE}.
(iv) All $v>g$ satisfy $G(v)>m\,c_1$ if and only if $G(g)\ge m\,c_1$; for $g\ll L$, $G(g)\approx\sigma g$.
\end{proof}

\subsection{Proof of Proposition~\ref{prop:deter}}
\label{app:pf-deter}
\begin{proof}
(i) $\rho T=uNT=u\Omega$. With $\rho=u\Omega/T$, $c_1(T)=u\Omega\,(e^{\lambda T}-1)/(\lambda T)$, and $(e^x-1)/x$ is increasing for $x>0$.
(ii) By Proposition~\ref{prop:e2e} with prize $G(v)-\pi_aF$, the ratio of expected net prize to expected cost is $(G(v)-\pi_aF)e^{-\lambda T}\big/\bigl(m\rho(1-e^{-\lambda T})/\lambda\bigr)=(G(v)-\pi_aF)/(m\,c_1(T))$. Its supremum over $v$ replaces $G(v)$ by $\sigma L$, and substituting $c_1=u\Omega(e^{\lambda T}-1)/(\lambda T)$ gives~\eqref{eq:psi}. Profit is positive for some $v$ exactly when this supremum exceeds one.
(iii) $\Psi\le 1$ reads $\sigma L-\pi_aF\le m\,c_1(T)=m\rho(e^{\lambda T}-1)/\lambda$, which is~\eqref{eq:rhodet}.
\end{proof}

\subsection{Proof of Lemma~\ref{lem:demand}}
\label{app:pf-demand}
\begin{proof}
Write $c=\tilde r+\theta$. The first-order condition of~\eqref{eq:userpayoff} with respect to $x_i$ is
\begin{equation}
  (1-\alpha)\,x_i^{-\alpha}\bigl(N^{\gamma}Au_i\bigr)^{\alpha}=c
  \quad\Longrightarrow\quad
  x_i^*=N^{\gamma}Au_i\Bigl(\frac{1-\alpha}{c}\Bigr)^{1/\alpha}. \tag{A.1}
\end{equation}
The objective is strictly concave in $x_i$, so (A.1) is the maximum. Substituting, and using $c\,x_i^*=(1-\alpha)(x_i^*)^{1-\alpha}(N^\gamma Au_i)^\alpha$, the maximized payoff is
\begin{equation}
  \alpha\,N^{\gamma}Au_i\Bigl(\frac{1-\alpha}{c}\Bigr)^{\frac{1-\alpha}{\alpha}}-\varphi. \tag{A.2}
\end{equation}
It is increasing in $u_i$, so users join if and only if $u_i\ge\underline u$, where (A.2) vanishes:
\begin{equation}
  \underline u=\frac{\varphi}{\alpha N^{\gamma}A}\Bigl(\frac{c}{1-\alpha}\Bigr)^{\frac{1-\alpha}{\alpha}}. \tag{A.3}
\end{equation}
The user base is $N=1-G(\underline u)=(U/\underline u)^{\xi}$. Substituting (A.3) gives an equation in $N$ alone,
\begin{equation}
  N^{1-\xi\gamma}=\Bigl(\frac{U\alpha A}{\varphi}\Bigr)^{\xi}\Bigl(\frac{1-\alpha}{c}\Bigr)^{\frac{\xi(1-\alpha)}{\alpha}}, \tag{A.4}
\end{equation}
and since $\xi\gamma<1$ this has one positive solution, with $N\propto c^{-\eta}$. This is the first part of~\eqref{eq:lemma}. Next, $\int_{u\ge\underline u}u\,dG(u)=\xi U^{\xi}\underline u^{1-\xi}/(\xi-1)=\xi N\underline u/(\xi-1)$, so by (A.1) and (A.3)
\begin{equation}
\begin{aligned}
  X&=\int_{u\ge\underline u}x^*\,dG(u)\\
   &=N^{\gamma}A\Bigl(\frac{1-\alpha}{c}\Bigr)^{1/\alpha}\frac{\xi N\underline u}{\xi-1}\\
   &=\frac{\xi(1-\alpha)}{\alpha(\xi-1)}\cdot\frac{\varphi N}{c}.
\end{aligned}
\tag{A.5}
\end{equation}
Hence $X\propto N/c\propto c^{-(1+\eta)}$, and $P=X/M$ gives the second part. Integrating (A.2) over $u\ge\underline u$ and using (A.3),
\begin{equation}
  S=\varphi\,\frac{\xi N}{\xi-1}-\varphi N=\frac{\varphi N}{\xi-1}. \tag{A.6}
\end{equation}
\end{proof}

\subsection{Proof of Proposition~\ref{prop:laffer}}
\label{app:pf-laffer}
\begin{proof}
By Lemma~\ref{lem:demand}, $R(\theta)=X_0\,\tilde r^{\varepsilon}\,\theta(\tilde r+\theta)^{-\varepsilon}$ and
\begin{equation}
  R'(\theta)=X_0\,\tilde r^{\varepsilon}(\tilde r+\theta)^{-\varepsilon-1}\bigl[\tilde r-(\varepsilon-1)\theta\bigr]. \tag{A.7}
\end{equation}
Since $\varepsilon>1$, $R'$ is positive below $\theta^*=\tilde r/(\varepsilon-1)$ and negative above it, and $R(\theta)\sim X_0\tilde r^{\varepsilon}\theta^{1-\varepsilon}\to 0$. This is (i). Evaluating, $\tilde r+\theta^*=\tilde r\varepsilon/(\varepsilon-1)$, so $R(\theta^*)=X_0\,\tilde r\,(\varepsilon-1)^{\varepsilon-1}\varepsilon^{-\varepsilon}$, which is (ii), and $P(\theta^*)/P_0=((\varepsilon-1)/\varepsilon)^{\varepsilon}$. The function $(1-1/\varepsilon)^{\varepsilon}$ is positive and increases to $1/e$, which is (iii). An attacker whose costs are non-decreasing in $\theta$ chooses a rate no higher than $\theta^*$, so the value it leaves is no lower.
\end{proof}

\subsection{Proof of Proposition~\ref{prop:welfare}}
\label{app:pf-welfare}
\begin{proof}
By (A.6) and $N\propto c^{-\eta}$, $dS/d\theta=-\eta S/c=-\eta\varphi N/((\xi-1)c)$. By (A.5), $X=\xi(1-\alpha)\varphi N/(\alpha(\xi-1)c)$, and $\eta=\xi(1-\alpha)/(\alpha(1-\xi\gamma))$, so
\begin{equation}
  \frac{dS}{d\theta}=-\frac{X}{1-\xi\gamma}. \tag{A.8}
\end{equation}
Also $R'(\theta)=X+\theta X'(\theta)$ with $X'<0$, and $W'=S'+\sigma R'-K'$ with $K'\ge 0$ and $0\le\sigma\le 1$. If $R'(\theta)\ge 0$, then $\sigma R'\le R'$ and
\begin{equation}
  W'(\theta)\le-\frac{X}{1-\xi\gamma}+X+\theta X'=-\frac{\xi\gamma}{1-\xi\gamma}X+\theta X'\le 0, \tag{A.9}
\end{equation}
with strict inequality for $\theta>0$. If $R'(\theta)<0$, then $\sigma R'\le 0$ and $W'(\theta)\le -X/(1-\xi\gamma)<0$. So $W'<0$ for every $\theta>0$ and $W$ is strictly decreasing.
The ratio of users' marginal loss to the marginal take is $X/\bigl((1-\xi\gamma)R'\bigr)\ge 1/(1-\xi\gamma)$ wherever $R'>0$.
\end{proof}

\subsection{Proof of Proposition~\ref{prop:deteq} and Corollary~\ref{cor:value}}
\label{app:pf-deteq}
\begin{proof}
Take the attackers' rule as given. A user with a payment $v>v^*$ loses $w\,v$ in expectation if it sends the payment whole. If it splits the payment into $n=\lceil v/v^*\rceil$ transactions, each at most $v^*$, it pays $(n-1)g\le g\,v/v^*$ in extra fees and, by Proposition~\ref{prop:e2e}, none of the pieces is a profitable target. When $g/v^*<w$ splitting is strictly cheaper, so every payment is at most $v^*$. Given that, no payment is a profitable target, so attacking nothing is a best response for attackers and their profit is zero. This is (i). A user holding $x$ makes payments worth $\kappa_p x$ per unit time and pays at most $\kappa_p x\,g/v^*$ in extra fees, which is linear in $x$ and so acts as a wedge of at most $\theta_d$; this is (ii). Demand and adoption are decreasing in the wedge, so Lemma~\ref{lem:demand} at $\theta=\theta_d$ bounds the value from below, and since attackers earn nothing the fall in $S$ is offset by no gain; this is (iii). If $g/v^*\ge w$ the comparison reverses. Substituting $v^*=m\rho(e^{\lambda T}-1)/(\lambda\sigma)$ and $w=s\,a\,e^{-\lambda T}$ into $g/v^*<w$ gives~\eqref{eq:rhodd}, and $\theta_d/\tilde r=\kappa_p g\lambda\sigma/(\tilde r\,m\,\rho(e^{\lambda T}-1))=\rho_v/\rho$ gives~\eqref{eq:value}. Setting the bound to $1/2$ gives $\rho=\rho_v/(2^{1/\varepsilon}-1)$.
\end{proof}

\paragraph{Checks.}
The closed forms for $N$, $X$ and $S$ were compared with a numerical solution of the model's primitives, in which each user's problem is maximized numerically and the adoption fixed point is found by root-finding, at 60 random parameter sets (largest relative error $6\times10^{-8}$). The elasticities, the peak of $R$, Eq.~(A.8), the sign of $W'$ and the equivalence in~\eqref{eq:rhodd} were each checked at 500 to 2{,}000 random draws.

\end{document}